# 100% Meissner diamagnetism in zero-field cooled highly compressed $Pr_4Ni_3O_{10-\delta}$

Aleksandr V. Korolev[1] and Evgeny F. Talantsev[1,2]*

[1]M.N. Miheev Institute of Metal Physics, Ural Branch, Russian Academy of Sciences, 18, Sofya Kovalevskaya St., Ekaterinburg, 620108, Russia
[2]Nanotech Centre, Ural Federal University, 19 Mira St, Ekaterinburg 620002 Russia

* evgeny.talantsev@imp.uran.ru

## Abstract

The discovery of high-temperature superconductivity in pressurized bulk Ruddlesden-Popper (RP) nickelates $R_{n+1}Ni_nO_{3n+1}$ (R=La or Pr, and n=2, 3, 4 opened a new window to study the phenomenon of superconductivity in oxides. Several research groups have detected a diamagnetic moment in nickelate samples subjected to pressure, under zero-field-cooled (ZFC) conditions. The next question concerns the determination of the volume fraction $f$ of the superconducting phase in these pressurized samples. To date, all groups have reported their values for $f$ based on the postulate that $f$ equals to the amplitude of the internal magnetic susceptibility $\chi_{in}$ measured in the ZFC mode, $f \equiv |\chi_{\mathrm{in}}|$. For instance, Pei et al (2026 *Sci. China-Phys. Mech. Astron.* **69** 237011) reported that $f \equiv |\chi_{\mathrm{in}}(P = 42.2\ \mathrm{GPa}, H = 795.77\ \mathrm{A/m}, T = 5\ \mathrm{K})| \cong 0.80$ in the $Pr_4Ni_3O_{10-\delta}$ sample. To the best of our knowledge, we note that the postulate $f \equiv \chi_{\mathrm{in}}$ has neither been demonstrated through a rigorous and general theoretical derivation (covering all possible experimental scenarios) nor confirmed by direct experiments. Furthermore, we have calculated the magnetic moment of an ideal superconducting sample, $m_{\mathrm{Meissner}}(H_{\mathrm{a}}=795.77\ \mathrm{A/m})$, with dimensions identical to those of the $Pr_4Ni_3O_{10-\delta}$ sample studied by Pei et al (2026 *Sci. China-Phys. Mech. Astron.* **69** 237011), and we have found that this value, $m_{\mathrm{Meissner}}(H_{\mathrm{a}}=795.77\ \mathrm{A/m})$, is equal to the experimental magnetic moment $m_{\mathrm{ZFC,sample}}(P=42.2\ \mathrm{GPa}, H_{\mathrm{a}}=795.77\ \mathrm{A/m}, T=5\ \mathrm{K})$ reported by Pei et al (2026 *Sci. China-Phys. Mech. Astron.* **69** 237011). Based on this, we conclude that, *de facto*, the complete Meissner state has been observed in pressurized Ruddlesden-Popper bulk nickelate by Pei et al. (2026 *Sci. China-Phys. Mech. Astron.* **69** 237011). Finally, we invite the scientific community to develop detailed instructions regarding methods and procedures, and to clearly define the respective limitations of each method, concerning data obtained from experiments on the magnetization of superconductors.

# I. Introduction

High-temperature superconductivity (HTS) in nickel oxide compounds was predicted by Anisimov et al [1] in 1999. The experimental discovery of the phenomenon in several nanometer-thick $Nd_{1-x}Sr_xNiO_2$ films [2] occurred twenty years later. Recently, high-temperature superconductivity in another nickelate phases, commonly described as Ruddlesden-Popper (RP) nickelates, the highly compressed bulk nickelate phase $La_3Ni_2O_{7-\delta}$ has been reported [3]. It should be noted that bulk RP nickelate phase $La_3Ni_2O_{7-\delta}$ was first synthesized more than four decades ago [4], and has been intensively studied [5–8] since then (including studies at high pressure [9]). Notably, two decades ago [10], epitaxial $La_{n+1}Ni_nO_{3n+1}$ ($n = 1,2,3,\infty$) thin films with thicknesses of 130-200 nm were fabricated and studied. However, temperature-dependent resistivity $\rho(T)$ in these films was measured in the range of $300\ K \lesssim T \lesssim 900\ K$ [10], that probable HTS state in these films was unexplored. Only in recent experiments on practically defectless bulk $La_{n+1}Ni_nO_{3n+1}$ ($n=2,3,4$) samples at pressures above 10 GPa the HTS have been detected.

The diamagnetic state in ZFC pressurized RP nickelates has been detected by several research groups [11–14]. The next question concerns the determination of the volume fraction $f$ of the superconducting phase in these pressurized samples. For instance, Zhu et al [11] reported that the superconducting volume fraction $f$ in their $La_4Ni_3O_{10}$ single crystals reaches 81–86%. Zhang et al. [13] reported that in their $Pr_4Ni_3O_{10}$ single crystals, $f$ exceeds 80%. The method used in works [11–14] to extract the superconducting volume fraction, $f$, from the measured ZFC magnetic moment of the sample, $m_{\text{ZFC,sample}}$, has been described and commented in details [15–19]. In short, it was postulated that the absolute value of the so-called internal magnetic susceptibility, $|\chi_{\text{in}}|$, is equal to the superconducting volume fraction, $f$:

$$f \equiv |\chi_{\mathrm{in}}| = \frac{\left|\frac{m_{\mathrm{ZFC,sample}}}{V} \times \frac{1}{H_{\mathrm{a}}}\right|}{1 + N \times \left|\frac{m_{\mathrm{ZFC,sample}}}{V} \times \frac{1}{H_{\mathrm{a}}}\right|} \tag{1}$$

where $m_{\mathrm{ZFC,sample}}$ is the magnetic moment of the sample measured in the experiment, $V$ is the volume of the sample, $H_{\mathrm{a}}$ is the applied magnetic field, and $N$ is the magnetometric demagnetization factor [20–25], which, for real samples, satisfies the condition:

$$0 < N < 1. \tag{2}$$

We thoroughly examined all bibliographic sources cited in [17,18], specifically those stated to have used Equation 1 to determine $f$. In doing so, we found that none of these sources provide a derivation for the central postulate:

$$f \equiv |\chi_{\mathrm{in}}|. \tag{3}$$

Using Equations 1–3, Pei et al. [12] determined that their pressurized $Pr_4Ni_3O_{10}$ single crystal exhibits a superconducting volume fraction exceeding 80% ($f > 0.80$) at $P = 42.2\ \mathrm{GPa}$.

A different approach was used by Korolev et al. [15,16,19] to analyse experimental $m_{\mathrm{ZFC,sample}}$ data in pressurized Ruddlesden–Popper nickelates. Applying this method, we found that the pressurized $Pr_4Ni_3O_{10}$ single crystal at $P = 42.2\ \mathrm{GPa}$ [12] exhibits a full 100% Meissner phase ($f = 1.00$), as detailed below.

Given that these two methodologies lead to markedly different estimates of the superconducting volume fraction $f$, we invite the scientific community to establish standardized protocols and guidelines, together with clearly defined units and limits of applicability for each method, for analysing experimental magnetization data of superconductors. As our first step in this direction, we outline a procedure for analysing ZFC magnetization data to determine whether a sample is in the Meissner state within the framework proposed by Korolev et al. [15,16,19]. We demonstrate this approach using the magnetization data reported by Pei et al. [12] for a highly compressed $Pr_4Ni_3O_{10}$ single crystal.

## II. Definitions, data and units

First, it should be noted that in the majority of the papers [11,13,14] (with the exception of Pei et al. [12]) on highly compressed RP nickelates the authors reported ZFC and FC magnetization data in Gaussian units while presenting magnetoresistance data in SI units. There is no physical justification for using inconsistent unit systems across closely related datasets.

Furthermore, Refs. [11,13,14] misuse both the symbol and units for the applied magnetic field. For example, Zhang et al. [13] use expressions similar to the following:

$$\mu_0 H = 20 \text{ Oe}. \tag{4}$$

The correct form of Equation 4 can be written in one of three ways [26]:

$$\begin{cases} \mu_0 H = 2 \text{ mT (SI)} \\ H = 1591.5 \, \frac{\text{A}}{\text{m}} \text{ (SI)} \\ H = 20 \text{ Oe (CGS)} \end{cases}. \tag{5}$$

In addition, Refs. [11,13,14] invoke the concept of an internal magnetic field $H_{\text{in}}$, rendering the overall calculation of quantities even more convoluted. To avoid any ambiguity, throughout this report we rely exclusively on the externally applied magnetic field, denoted by $H_{\text{a}}$, and, following a recent call for the exclusive adoption of the SI system [26], have recalculated all reported values for RP nickelates in SI units.

The fundamental reason that the concept of internal magnetic field $H_{\text{in}}$ cannot be used for quantitative analysis of ZFC data, because the magnetization data measured in the ZFC regime are amenable to quantitative analysis, if the following conditions are satisfied:

The fundamental reason why the concept of an internal magnetic field $H_{\text{in}}$ cannot be directly used for a general quantitative analysis of ZFC data is that ZFC magnetization measurements are amenable to quantitative analysis only when the following conditions are satisfied:

$$\begin{cases} B_{\text{in}} = 0 \\ d \gg \lambda(0) \\ H_{\text{a}} < H_{\text{en}} = H_{\text{c1}} \times (1 - N) \\ H_{\text{in}} = -M \end{cases}, \tag{6}$$

where $B_{\text{in}}$ is the magnetic flux density throughout the bulk of the sample (excluding a thin surface layer of thickness $\lambda(T \to 0\ \text{K})$, within which the flux density decays rapidly toward the interior, approximately exponentially [27]); $d$ is the characteristic planar dimension of the sample in the plane perpendicular to the applied magnetic field $H_{\text{a}}$; and $H_{\text{en}}$ is the threshold field at which the first Abrikosov vortex enters the sample.

One of the key parameters in Equation 6 is the magnetometric demagnetization factor $N$, which is *fundamentally defined and can be calculated only* in *the Meissner state of the superconducting sample* provided that the sample shape, dimensions, and direction of the applied magnetic field $H_{\text{a}}$ are known.

If the condition $B_{\text{in}} = 0$ (Equation 6) is not satisfied (which constitutes the implicit, undisclosed assumption underlying Equation 1), then Equation 3 is no longer valid, because the magnetometric demagnetization factor $N$ appearing in the Equations 1,3 — whether calculated via [22]:

$$N = \frac{1}{1 + 1.6 \times \frac{h}{d}}, \tag{7}$$

where $h$ is the height of the cylindrical sample, and $d$ is the cylinder diameter, or any other, more accurate expression [21,23,28,29] — is derived under the strict assumption that $B_{\text{in}} = 0$.

Some research groups have defined $N$ for a given sample from the initial slope of the virgin curve in $M(H_{\text{a}})$ measurements at low $H_{\text{a}}$. However, this approach is not strictly valid either: if, for example, half of the sample is non-superconducting, the initial slope of the $M(H_\mathrm{a})$ curve changes accordingly [30,31]. Without independent knowledge of the true superconducting volume fraction and its spatial distribution within the sample, this measured slope would be erroneously interpreted as the geometric demagnetization factor $N$ for the sample.

Furthermore, in several studies on RP nickelates (e.g., Zhu et al. [11]), the symbol $M$ is used to represent the sample's magnetic moment. This designation is incorrect in both Gaussian and SI units, where $M$ is reserved strictly for magnetization [26]. While Zhu et al. [11] also reported ZFC magnetization plots for their samples S5 and S7 [11], the lack of information regarding sample dimensions and geometry prevented us from analysing these datasets.

Datasets for this study were manually digitized from figures in the original paper [12] by using the *ScanIt* software [32].

## III. Proposed methodology

The primary idea of the methodology [15,16,19] rests on the postulate that, in the Meissner state, the experimentally measured ZFC magnetic moment of the sample, $m_\mathrm{ZFC,sample,exp}$, equals the calculated magnetic moment of the sample in the Meissner state, $m_\mathrm{Meissner}$:

$$m_\mathrm{ZFC,sample,exp} = m_\mathrm{Meissner}. \tag{8}$$

Because a detailed description of the experimental techniques used to measure $m_\mathrm{ZFC,sample,exp}$ is beyond the scope of this paper, we assume the reported $m_\mathrm{ZFC,sample,exp}$ values to be accurate and focus here on describing how to calculate $m_\mathrm{Meissner}$.

### 3.1. *Calculation of the magnetometric demagnetization factor* $N$.

For cuboid samples, an analytical expression accurate to within 1% has been provided by Aharoni [21] for the case in which $H_\mathrm{a}$ is applied along the sample thickness:

$$N_{\text{cuboid}} = \frac{1}{\pi} \times \left[ \frac{b^2-c^2}{2b} ln\left(\frac{\sqrt{a^2+b^2+c^2}-a}{\sqrt{a^2+b^2+c^2}+a}\right) + \frac{a^2-c^2}{2ac} ln\left(\frac{\sqrt{a^2+b^2+c^2}-b}{\sqrt{a^2+b^2+c^2}+b}\right) + \frac{b}{2c} ln\left(\frac{\sqrt{a^2+b^2}+a}{\sqrt{a^2+b^2}-a}\right) + \right.$$
$$\frac{a}{2c} ln\left(\frac{\sqrt{a^2+b^2}+b}{\sqrt{a^2+b^2}-b}\right) + \frac{c}{2a} ln\left(\frac{\sqrt{b^2+c^2}-b}{\sqrt{b^2+c^2}+b}\right) + \frac{c}{2b} ln\left(\frac{\sqrt{a^2+c^2}-a}{\sqrt{a^2+c^2}+a}\right) + 2 \times arctan\left(\frac{ab}{c\sqrt{a^2+b^2+c^2}}\right) +$$
$$\frac{a^3+b^3-2c^3}{3abc} + \frac{a^2+b^2-2c^2}{3abc}\sqrt{a^2+b^2+c^2} + \frac{c}{ab}\left(\sqrt{a^2+c^2}+\sqrt{b^2+c^2}\right) -$$
$$\left. \frac{(a^2+b^2)^{3/2}+(b^2+c^2)^{3/2}+(c^2+a^2)^{3/2}}{3abc} \right], \tag{9}$$

where $2a$ is the sample width, $2b$ is the sample length, and $2c$ is the sample thickness.

In all published papers on pressurized RP nickelates authors reported that their samples can be approximated by cylinders. For samples of cylindrical shape, an analytical expression to within 1% has been provided by Brandt [23] for the case in which $H_{\text{a}}$ is applied along the cylinder axis:

In all published studies on pressurized RP nickelates, the authors reported that their samples can be approximated as cylinder. For cylindrical samples, an analytical expression for $N$ accurate to within 1% has been provided by Brandt [23] for the case in which $H_{\text{a}}$ is applied along the cylinder axis:

$$N_{\text{cylinder}} = 1 - \frac{1}{1+q\times\frac{d}{h}}, \tag{10}$$

$$q = \frac{4}{3\pi} + \frac{2}{3\pi} \times tanh\left(1.27 \times \frac{h}{d} \times ln\left(1+\frac{d}{h}\right)\right) \tag{11}$$

where $d$ is the diameter of the cylinder, and $h$ is the height of the cylinder.

### 3.2. *Calculation of the sample volume* $V_{\text{sample}}(P,T)$.

In practically all studies on magnetism in superconductors, there is an implicit assumption that the sample volume at low temperatures and ambient pressure, $V(P = 1.01 \times 10^5\ Pa, T \ll 300\ \text{K})$, is equal to its volume at ambient conditions, $V(P = 1.01 \times 10^5\ Pa, T = 300\ \text{K})$. Strictly speaking, this assumption is incorrect even for samples measured at ambient pressure, and it is certainly invalid for samples subjected to both low temperatures and high pressures, $V(P \gg 1.01 \times 10^5 \ Pa, T \ll 300 \text{ K})$.

To the best of our knowledge, there are two studies [12,33] in which low-temperature, high-pressure measurements of the lattice parameters have been performed on the RP nickelates. Furthermore, because RP nickelates possess a layered crystal lattice, the pressure dependences of the lattice parameters differ along different crystallographic directions.

Keeping these complications in mind, the practical approach used to date for analyzing ZFC data in RP nickelates relies on the following two assumptions:

1. The calculated magnetometric demagnetization factor $N$ remains unchanged under pressure and temperature variations. This assumption is adopted across all published ZFC studies on RP nickelates [11–14].

2. The sample volume $V(P,T)$ is independent of temperature:

$$V_{\text{sample}}(P,T) = \left(\frac{V_{\text{unit cell}}(P,T=300 \text{ K})}{V_{\text{unit cell}}(P=1.01\times10^5 \text{ Pa},T=300 \text{ K})}\right) \times V_{\text{sample}}(P = 1.01 \times 10^5 \text{ Pa}, T = 300 \text{ K}), \quad (12)$$

where the relative change of the unit cell volume on pressure, $\left(\frac{V_{\text{unit crell}}(P,T=300 \text{ K})}{V_{\text{unit cell}}(P=1.01\times10^5 \text{ Pa},T=300 \text{ K})}\right)$, is given in almost all experimental papers where the superconducting state of RP nickelate is studied. The assumption of Equation 12 can be used if low-temperature XRD data are not available.

In a rare example of a detailed experimental investigation, Pei et al. [12] performed low-temperature, high-pressure X-ray diffraction (XRD) measurements, reporting the resulting unit-cell volume datasets, $V_{\text{unit cell}}(P,T)$, for a $Pr_4Ni_3O_{10}$ single crystal in Supplementary Tables S1 and S2 [12]. In the result, the values for unit cell volume as function of pressure and temperature for the $Pr_4Ni_3O_{10-\delta}$ single crystal (given in Supplementary Tables S1 and S2 [12]) can be used to make the interpolative/extrapolative calculations. In our further calculations we assumed that [12]:

$$V_{\text{unit cell}}(P = 1.01 \times 10^5 \text{ Pa}, T = 300 \text{ K}) = V_{\text{unit cell}}(P = 3.1 \times 10^9 \text{ Pa}, T = 269 \text{ K}) = 3.9543 \times 10^{-28} \text{ m}^3, \tag{13}$$

because the $V_{\text{unit cell}}(P = 1.01 \times 10^5 \text{ Pa}, T = 300 \text{ K})$ was not reported in [12].

Based on that in this study we performed sample volume calculations based on the equation:

$$V_{\text{sample}}(P, T = 16 \text{ K}) = \left( \frac{V_{\text{unit cell}}(P, T = 16 \text{ K})}{V_{\text{unit cell}}\left(P = 3.1 \times 10^9 \text{ Pa}, T = 300 \text{ K}\right)} \right) \times V_{\text{sample}}(P = 1.01 \times 10^5 \ Pa, T = 300 \text{ K}), \tag{14}$$

### 3.3. *Calculation of the Meissner magnetic moment amplitude of a highly compressed sample.*

The calculations need to be performed by the following equation:

$$m_{\text{Meissner}}(T, P, H_{\text{a}}) = V_{\text{sample}}(T, P) \times \frac{H_{\text{a}}}{1-N} = \left( \frac{V_{\text{unit cell}}(P, T = 16 \text{ K})}{V_{\text{unit cell}}(P = 3.1 \times 10^9 \text{ Pa}, T = 300 \text{ K})} \right) \times V_{\text{sample}}\left(P = 1.01 \times 10^5 \ Pa, T = 300 \text{ K}\right) \times \frac{H_{\text{a}}}{1-N} \tag{15}$$

### 3.4. *Calculation of the background line for the ZFC experimental data*.

Several additional procedures are associated with analysing ZFC and FC data measured in highly compressed superconductors. These arise primarily from the fact that the studied sample is enclosed inside a diamond anvil cell (DAC). Due to its overwhelmingly large mass compared with that of the sample, the magnetic moment of the DAC substantially exceeds the sample's magnetic moment. Because a DAC comprises numerous components fabricated from various materials, its total magnetic susceptibility is inherently non-zero and non-linear, particularly when the temperature is varied across a wide range such as 5 to 300 K.

Recently, Minkov et al. [34–36] provided a detailed procedure for analysing virgin isothermal magnetization curves (where the independent variable is the applied magnetic field $H_{\text{a}}$) in highly compressed superconductors. Here, we consider datasets obtained from a different type of experiment, namely ZFC measurements (in which the independent variable is the sample temperature $T$), where also raw measured datasets $m_{\text{meas}}(T, P, H_{\text{a}})$ need to be extracted from the large contribution originated from the DAC.

Here, we consider datasets obtained from a different type of experiment, namely ZFC measurements (in which the independent variable is the sample temperature T), in which the raw sample magnetic moment $m_{\text{ZFC,meas}}(T, P, H_{\text{a}})$ must also be isolated from the large background signal arising from the DAC.

In full analogy with the mathematical approach used to analyze virgin isothermal magnetization curves [37] (despite the completely different physics underlying the background subtraction), we recommend approximating the normal-state background above $T_c$ using a linear function:

$$m_{\text{ZFC,meas}}(T \geq T_c, P, H_{\text{a}}) = m_{\text{ZFC,0,meas}}(P, H_{\text{a}}) + k(P, H_{\text{a}}) \times T \tag{16}$$

where $m_{\text{ZFC,0,meas}}(P, H_{\text{a}})$ and $k(P, H_{\text{a}})$ are free fitting parameters.

In accordance with Equation 16, raw $m_{\text{ZFC,sample,meas}}(T, P, H_{\text{a}})$ data must be recorded over a sufficiently wide temperature interval above $T_c$ so that the free fitting parameters can be determined with reliable accuracy. In practice, a temperature range of $T_c \leq T \leq 2 \times T_c$ satisfies this requirement. All subsequent data analysis should then be performed on the background-subtracted dataset:

$$m_{\text{ZFC,sample,exp}}(T \leq T_c, P, H_{\text{a}}) \equiv m_{\text{ZFC,meas}}(T, P, H_{\text{a}}) - \left(m_{\text{ZFC,0,meas}}(P, H_{\text{a}}) + k(P, H_{\text{a}}) \times T\right) \tag{17}$$

### 3.5. *Comparison of the calculated Meissner magnetic moment with the experimentally measured ZFC magnetic moment of the sample.*

Our approach is to show the value of $-m_{\text{Meissner}}(T, P, H_{\text{a}})$ in the plot with experimental $m_{\text{ZFC,sample,exp}}(T, P, H_{\text{a}})$ data, and calculate the ratio:

$$f_{exp/Meissner} \equiv \left| \frac{m_{\text{ZFC,sample,exp}}(T,P,H_{\text{a}})}{m_{\text{Meissner}}(T,P,H_{\text{a}})} \right| \tag{18}$$

Below, we demonstrate how our approach is applied to the ZFC data reported by Pei et al. [12] for a highly compressed $Pr_4Ni_3O_{10-\delta}$ single crystal.

## IV. Results

The analysis below uses data reported by Pei et al. [12] for a $Pr_4Ni_3O_{10-\delta}$ single crystal at $P = 42.2 \text{ GPa}$ and $P = 53.8 \text{ GPa}$. We first calculated the magnetometric demagnetization factor $N$ (assumed to be independent of pressure and temperature; see Section 3.1) and the sample volume $V_{\text{sample}}(P, T = 16 \text{ K})$ at both pressures, before analyzing the experimental data at three applied magnetic fields: $H_{\text{a}} = 795.77 \ \frac{\text{A}}{\text{m}}$, $1591.54 \ \frac{\text{A}}{\text{m}}$, and $2387.31 \ \frac{\text{A}}{\text{m}}$.

### 4.1. *Magnetometric demagnetization factor $N$ and sample volume $V_{\text{sample}}(P, T = 16 \ K)$*

The $Pr_4Ni_3O_{10-\delta}$ single crystal [12] has diameter $d = 1.6 \times 10^{-4} \text{ m}$ and thickness $h = 2.5 \times 10^{-5} \text{ m}$ [12]. Substituting these dimensions into Equations 10 and 11 gives the value for the magnetometric demagnetization factor:

$$N = 0.7635. \tag{19}$$

Sample volume at normal conditions is:

$$V_{\text{sample}}(P = 1.01 \times 10^{5} \text{ Pa}, T = 300 \text{ K}) = 5.027 \times 10^{-13} \text{ m}^3. \tag{20}$$

Table S2 contains values:

$$V_{\text{unit cell}}(P = 40.2 \text{ GPa}, T = 16 \text{ K}) = 3.4353 \times 10^{-28} \text{ m}^3, \tag{21}$$

$$V_{\text{unit cell}}(P = 44.3 \text{ GPa}, T = 16 \text{ K}) = 3.4184 \times 10^{-2 \ } \text{ m}^3, \tag{22}$$

$$V_{\text{unit cell}}(P = 49.1 \text{ GPa}, T = 16 \text{ K}) = 3.3789 \times 10^{-28} \text{ m}^3. \tag{23}$$

Using a linear approximation, we calculated the following values:

$$V_{\text{unit cell}}(P = 42.2\ \text{GPa}, T = 16\ \text{K}) = 3.4271 \times 10^{-28}\ \text{m}^3, \tag{24}$$

$$\frac{V_{\text{unit cell}}(P=4\ \ .2\ \text{GPa}, T=16\ \text{K})}{V_{\text{unit cell}}(P=3.1\times10^{9}\ \text{Pa}, T=269\ \text{K})} = \frac{3.4271\times10^{-28}\ \text{m}^3}{3.9543\times10^{-28}\ \text{m}^3} = 0.8667 \tag{25}$$

$$V_{\text{sample}}(P = 42.2\ \text{GPa}, T = 16\ \text{K}) = (5.027 \times 10^{-13}\ \text{m}^3) \times 0.8667 = 4.356 \times 10^{-13}\ \text{m}^3 \tag{26}$$

$$V_{\text{unit cell}}(P = 53.8\ \text{GPa}, T = 16\ \text{K}) = 3.3402 \times 10^{-28}\ \text{m}^3, \tag{27}$$

$$\frac{V_{\text{unit cell}}(P=53.8\ \text{GPa}, T=16\ \text{K})}{V_{\text{unit cell}}(P=3.1\times10^{9}\ \text{Pa}, T=269\ \text{K})} = \frac{3.3402\times10^{-28}\ \text{m}^3}{3.9543\times10^{-28}\ \text{m}^3} = 0.8447 \tag{28}$$

$$V_{\text{sample}}(P = 53.8\ \text{GPa}, T = 16\ \text{K}) = (5.027 \times 10^{-13}\ \text{m}^3) \times 0.8667 = 4.246 \times 10^{-13}\ \text{m}^3 \tag{29}$$

## 4.2. $H_{\text{a}} = 795.77\ \frac{\text{A}}{\text{m}}$

Substituting values from Equations 19 and 26 in Equation 15, one can obtain:

$$m_{\text{ZFC,Meissner}}\left(T = 16\ K, P = 42.2\ \text{GPa}, H_{\text{a}} = 795.77\frac{\text{A}}{\text{m}}\right) = \left(4.356 \times 10^{-13}\ \text{m}^3\right) \times \frac{795.77\frac{\text{A}}{\text{m}}}{1-0.7635} = 1.466 \times 10^{-9}\ \text{Am}^2. \tag{30}$$

Experimental data for the sample at $P = 42.2\ \text{GPa}$ and $H_{\text{a}} = 795.77\frac{\text{A}}{\text{m}}$ are reported in Figure S3,b [12]. We replot this dataset in Figure 1,a together with the background fit with Equation 17; the derived fitting parameters are provided in the caption of Figure 1.

In Figure 1,b the dataset of $m_{\text{ZFC,sample,exp}}\left(T, P = 42.2\ \text{GPa}, H_{\text{a}} = 795.77\frac{\text{A}}{\text{m}}\right)$ is shown.

The calculated ratio by Equation 18 is:

$$f_{exp/Meissner} \equiv \left|\frac{m_{\text{ZFC,sample,exp}}\left(T=7\ \text{K}, P=42.2\ \text{GPa}, H_{\text{a}}=795.77\frac{\text{A}}{\text{m}}\right)}{m_{\text{Meissner}}\left(T=16\ \text{K}, P=42.2\ \text{GPa}, H_{\text{a}}=795.77\frac{\text{A}}{\text{m}}\right)}\right| = \frac{1.63\times10^{-9}\ \text{Am}^2}{1.466\times10^{-9}\ \text{Am}^2} = 1.11 \tag{31}$$

A more extended discussion of these results is provided in Section 5; here, we simply note that it is not unusual for the measured magnetic moment to exceed the calculated value by up to ~20% [38–40], even in metallic alloy samples measured at ambient pressure, “… *suggesting a full Meissner state…* ” [41].

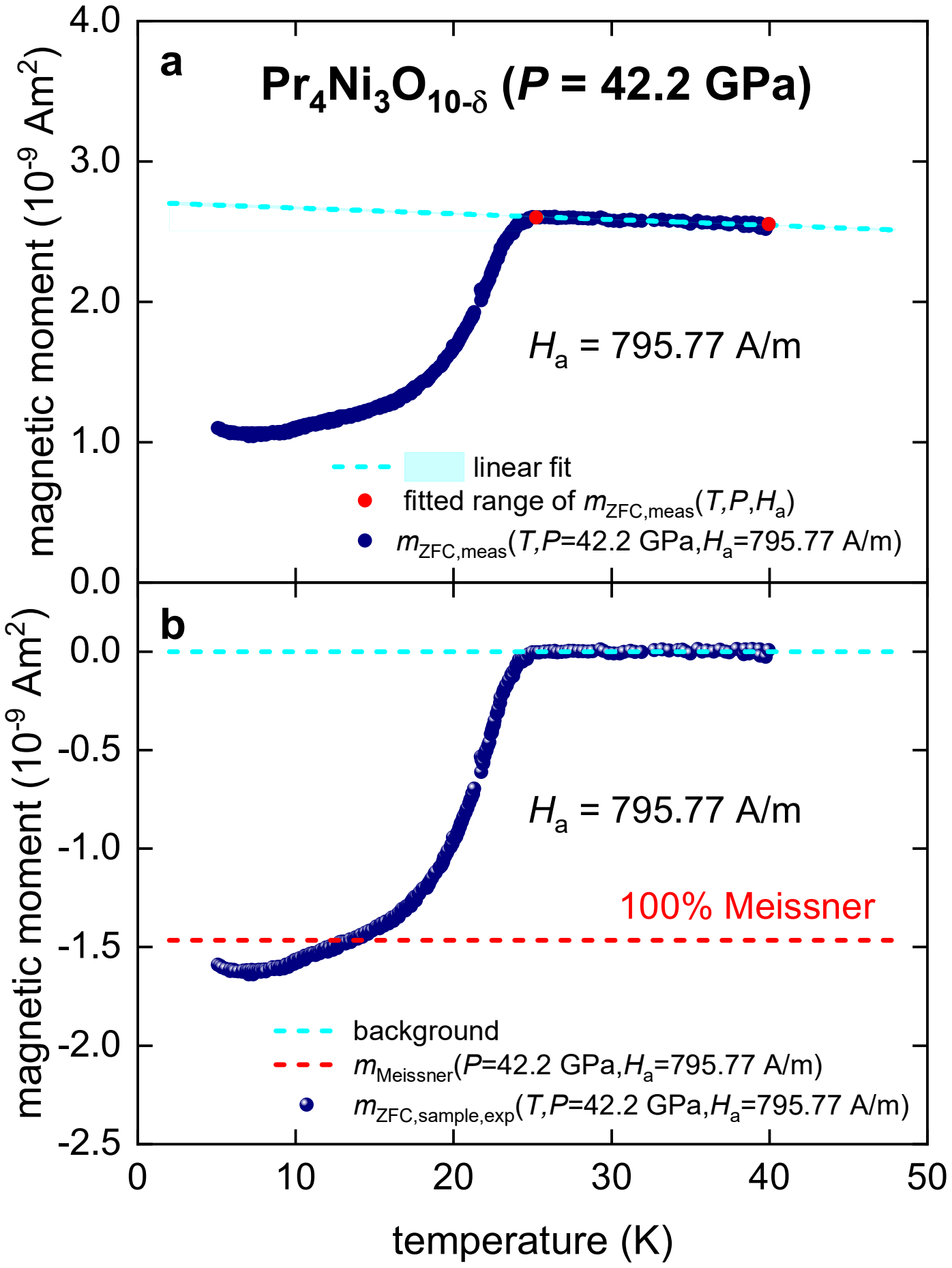

**Figure 1.** (a) $m_{\text{ZFC,measured}}\left(T, P = 42.2\ \text{GPa}, H_{\text{a}} = 795.77\ \frac{\text{A}}{\text{m}}\right)$ curves in $Pr_4Ni_3O_{10-\delta}$ single crystal [12]. Free fitting parameters for the background line (dash cyan line, Equation 17): $m_{\text{ZFC,0,meas}}(P, H_{\text{a}}) = (2.71 \pm 0.01) \times 10^{-9}\ \text{Am}^2$, and $k(P, H_{\text{a}}) = -(4.1 \pm 0.2) \times 10^{-12}\ \text{Am}^2/\text{K}$. (b) $m_{\text{ZFC,Meissner}}\left(P = 42.2\ \text{GPa}, H_{\text{a}} = 795.77 \frac{\text{A}}{\text{m}}\right)$ and $m_{\text{ZFC,sample,exp}}\left(T, P = 42.2\ \text{GPa}, H_{\text{a}} = 795.77\ \frac{\text{A}}{\text{m}}\right)$. The ratio $f_{exp/Meissner} \equiv \left|\frac{m_{\text{ZFC,sample,exp}}\left(T=7.0\ \text{K}, P=42.2\ \text{GPa}, H=795.77 \frac{\text{A}}{\text{m}}\right)}{m_{\text{Meissner}}\left(P=42.2\ \text{GPa}, H_{\text{a}}=795.77 \frac{\text{A}}{\text{m}}\right)}\right| = 1.11$.

The first step in the analysis of the data measured at $P = 53.8\ \text{GPa}$ is to calculate the $m_{\text{ZFC,Meissner}}$. Substituting values from Equations 19 and 29 in Equation 15 yields:

$$m_{\text{ZFC,Meissner}}\left(T = 16\ K, P = 53.8\ \text{GPa}, H_{\text{a}} = 795.77 \frac{\text{A}}{\text{m}}\right) = (4.246 \times 10^{-13}\ \text{m}^3) \times \frac{795.77 \frac{\text{A}}{\text{m}}}{1 - 0.7635} = 1.429 \times 10^{-9}\ \text{Am}^2. \tag{32}$$

Experimental data for the sample at $P = 53.8 \text{ GPa}$ and $H_{\text{a}} = 795.77 \frac{\text{A}}{\text{m}}$ were originally reported in Figure S3,c [12]. This dataset and fit with Equation 17 are shown in Figure 2,a; the derived fitting parameters are provided in the caption of Figure 2.

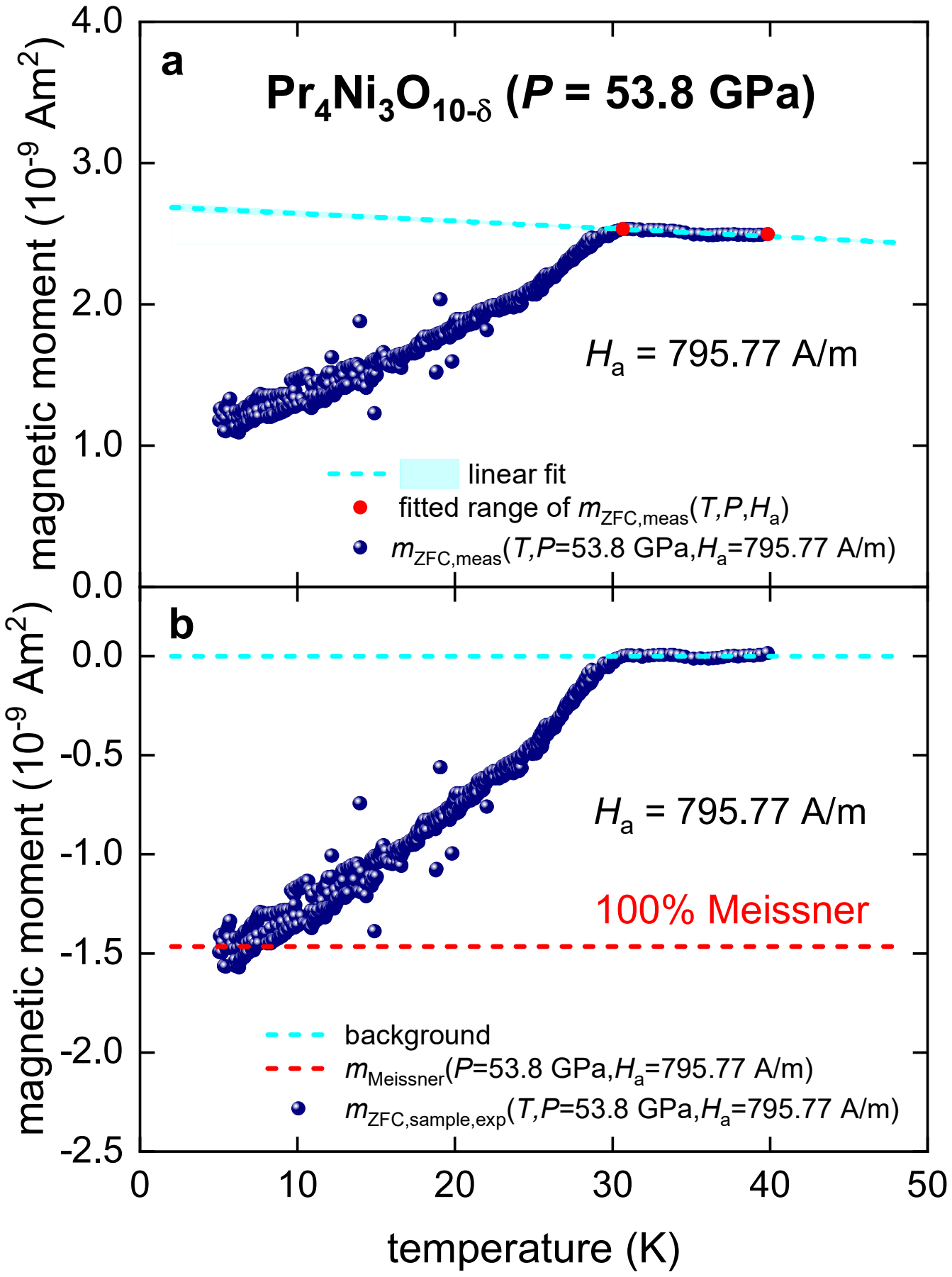

**Figure 2.** (a) $m_{\text{ZFC,measured}}\left(T, P = 53.8 \text{ GPa}, H_{\text{a}} = 795.77 \frac{\text{A}}{\text{m}}\right)$ curves in $Pr_4Ni_3O_{10-\delta}$ single crystal [12]. Free fitting parameters for the background line (dash cyan line, Equation 17): $m_{\text{ZFC,0,meas}}(P, H_{\text{a}}) = (2.70 \pm 0.02) \times 10^{-9} \text{ Am}^2$, and $k(P, H_{\text{a}}) = -(5.4 \pm 0.4) \times 10^{-12} \text{ Am}^2/\text{K}$. (b) $m_{\text{ZFC,Meissner}}\left(P = 53.8 \text{ GPa}, H_{\text{a}} = 795.77 \frac{\text{A}}{\text{m}}\right)$ and $m_{\text{ZFC,sample,exp}}\left(T, P = 53.8 \text{ GPa}, H_{\text{a}} = 795.77 \frac{\text{A}}{\text{m}}\right)$. The ratio $f_{exp/Meissner} \equiv \left|\frac{m_{\text{ZFC,sample,exp}}\left(T=5.7 \text{ K}, P=53.8 \text{ GPa}, H=795.77 \frac{\text{A}}{\text{m}}\right)}{m_{\text{Meissner}}\left(P=53.8 \text{ GPa}, H_{\text{a}}=79\ \ .77 \frac{\text{A}}{\text{m}}\right)}\right| \cong 0.93$. The ratio $f_{exp/Meissner} \equiv \left|\frac{m_{\text{ZFC,sample,exp}}\left(T=6.3 \text{ K}, P=53.8 \text{ GPa}, H=795.77 \frac{\text{A}}{\text{m}}\right)}{m_{\text{Meissner}}\left(P=53.8 \text{ GPa}, H_{\text{a}}=79\ \ .77 \frac{\text{A}}{\text{m}}\right)}\right| \cong 1.10$.

In Figure 2,b the dataset of $m_{\text{ZFC,sample,exp}}\left(T, P = 53.8 \text{ GPa}, H_{\text{a}} = 795.77 \frac{\text{A}}{\text{m}}\right)$ is shown. The calculated ratio by Equation 18 is within:

$$0.93 \leq f_{exp/Meissner} \equiv \left| \frac{m_{\text{ZFC,sample,exp}}\left(T=5.7\ \text{K},P=53.8\ \text{GPa},H_{\text{a}}=795.77\frac{\text{A}}{\text{m}}\right)}{1.429\times10^{-9}\ \text{Am}^2} \right| = \left| \frac{1.21\times10^{-9}\ \text{Am}^2}{1.429\times10^{-9}\ \text{Am}^2} \right| \tag{33}$$

$$f_{exp/Meissner} \equiv \left| \frac{m_{\text{ZFC,sample,exp}}\left(T=6.3\ \text{K},P=53.8\ \text{GPa},H_{\text{a}}=795.77\frac{\text{A}}{\text{m}}\right)}{1.429\times10^{-9}\ \text{Am}^2} \right| = \left| \frac{1.57\times10^{-9}\ \text{Am}^2}{1.429\times10^{-9}\ \text{Am}^2} \right| \leq 1.10 \tag{34}$$

### 4.3. $H_{\mathbf{a}} = \mathbf{1591.5}\ \frac{\mathbf{A}}{\mathbf{m}}$

Calculated Meissner moment for the sample at $P = 42.2\ \text{GPa}$ and $H_{\text{a}} = 1591.5\frac{\text{A}}{\text{m}}$ is:

$$m_{\text{ZFC,Meissner}}\left(T = 16\ K, P = 42.2\ \text{GPa}, H_{\text{a}} = 1591.5\frac{\text{A}}{\text{m}}\right) = \left(4.356 \times 10^{-13}\ \text{m}^3\right) \times \frac{1591.5\frac{\text{A}}{\text{m}}}{1-0.7635} = 2.932 \times 10^{-9}\ \text{Am}^2. \tag{35}$$

Experimental data for the sample at $P = 42.2\ \text{GPa}$ and $H_{\text{a}} = 1591.5\frac{\text{A}}{\text{m}}$ are reported in Figure 2,d [12]. We replot this dataset in Figure 3,a together with the background fit with Equation 17; the derived fitting parameters are provided in the caption of Figure 3. In Figure 3,b the dataset of $m_{\text{ZFC,sample,exp}}\left(T, P = 42.2\ \text{GPa}, H_{\text{a}} = 1591.5\frac{\text{A}}{\text{m}}\right)$ is shown.

The calculated ratio by Equation 18 is:

$$f_{exp/Meissner} \equiv \left| \frac{m_{\text{ZFC,sample,exp}}\left(T=7.2\ \text{K},P=42.2\ \text{GPa},H_{\text{a}}=1591.5\frac{\text{A}}{\text{m}}\right)}{m_{\text{Meissner}}\left(T=16\ \text{K},P=42.2\ \text{GPa},H_{\text{a}}=159\ \ .5\frac{\text{A}}{\text{m}}\right)} \right| = \frac{3.15\times10^{-9}\ \text{Am}^2}{2.932\times10^{-9}\ \text{Am}^2} = 1.07 \tag{36}$$

Calculated Meissner moment for the sample at $P = 53.8\ \text{GPa}$ and $H_{\text{a}} = 1591.5\frac{\text{A}}{\text{m}}$ is:

$$m_{\text{ZFC,Meissner}}\left(T = 16\ K, P = 53.8\ \text{GPa}, H_{\text{a}} = 1591.5\frac{\text{A}}{\text{m}}\right) = \left(4.246 \times 10^{-13}\ \text{m}^3\right) \times \frac{1591.5\frac{\text{A}}{\text{m}}}{1-0.7635} = 2.858 \times 10^{-9}\ \text{Am}^2. \tag{37}$$

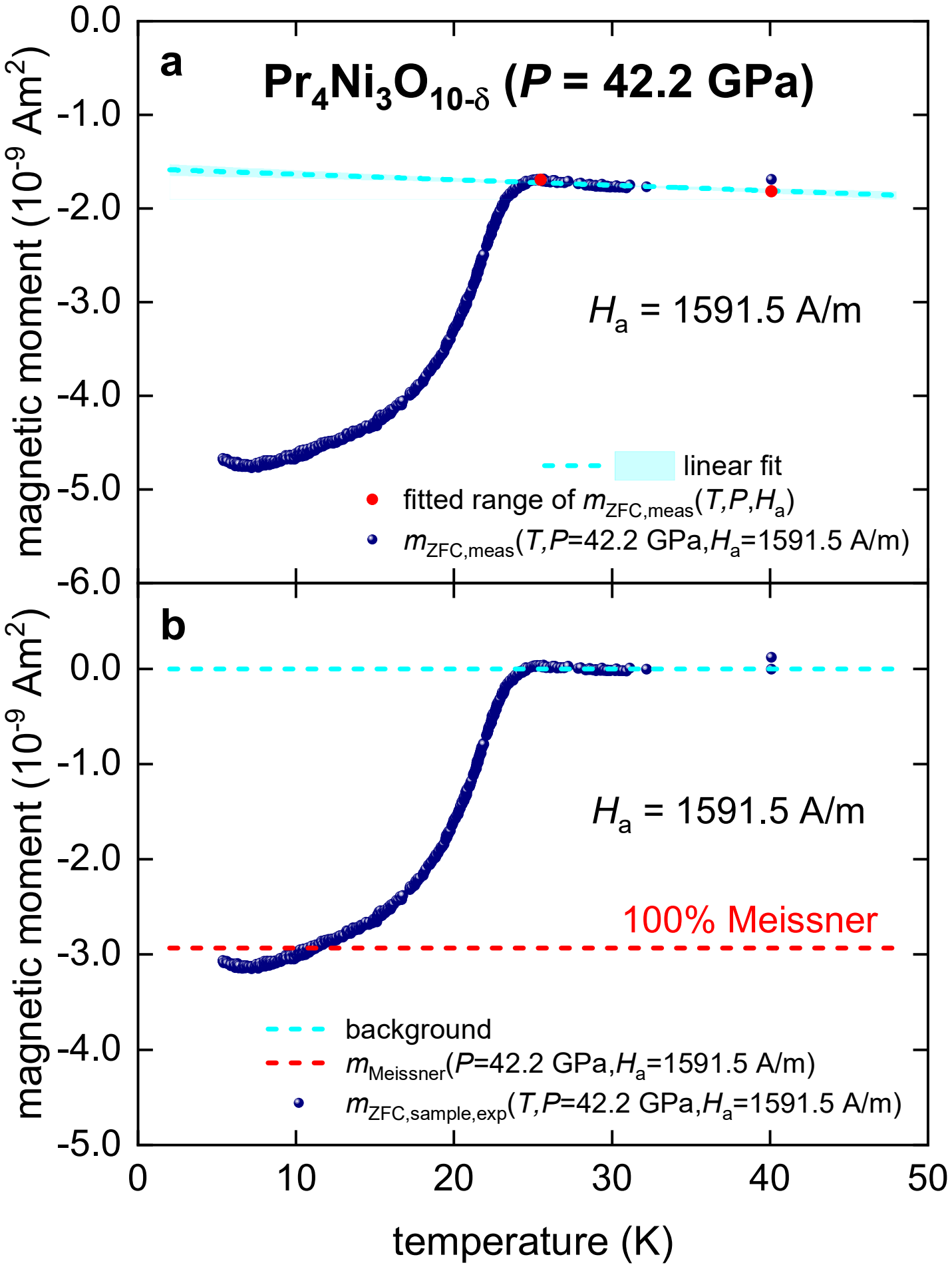

**Figure 3.** (a) $m_{\text{ZFC,measured}}\left(T, P = 42.2\ \text{GPa}, H_{\text{a}} = 1591.5\ \frac{\text{A}}{\text{m}}\right)$ curves in $Pr_4Ni_3O_{10-\delta}$ single crystal [12]. Free fitting parameters for the background line (dash cyan line, Equation 17): $m_{\text{ZFC,0,meas}}(P, H_{\text{a}}) = -(1.58 \pm 0.03) \times 10^{-9}\ \text{Am}^2$, and $k(P, H_{\text{a}}) = -(5.9 \pm 1.1) \times 10^{-12}\ \text{Am}^2/\text{K}$. (b) $m_{\text{ZFC,Meissner}}\left(P = 42.2\ \text{GPa}, H_{\text{a}} = 1591.5 \frac{\text{A}}{\text{m}}\right)$ and $m_{\text{ZFC,sample,exp}}\left(T, P = 42.2\ \text{GPa}, H_{\text{a}} = 1591.5\ \frac{\text{A}}{\text{m}}\right)$. The ratio $f_{exp/Meissner} \equiv \left|\frac{m_{\text{ZFC,sample,exp}}\left(T=7.2\ \text{K},P=42.2\ \text{GPa},H=1591.5\frac{\text{A}}{\text{m}}\right)}{m_{\text{Meissner}}\left(P=42.2\ \text{GPa},H_{\text{a}}=15\quad.5\frac{\text{A}}{\text{m}}\right)}\right| = 1.07$.

Experimental data for the sample at $P = 53.8\ \text{GPa}$ and $H_{\text{a}} = 1591.5 \frac{\text{A}}{\text{m}}$ are reported in Figure 2,e [12]. We replot this dataset in Figure 4,a together with the background fit with Equation 17; the derived fitting parameters are provided in the caption of Figure 4. In Figure 4,b the dataset of $m_{\text{ZFC,sample,exp}}\left(T, P = 53.8\ \text{GPa}, H_{\text{a}} = 1591.5 \frac{\text{A}}{\text{m}}\right)$ is shown.

The calculated ratio by Equation 18 is:

$$f_{exp/Meissner} \equiv \left|\frac{m_{\text{ZFC,sample,exp}}\left(T=5.2\ \text{K},P=53.8\ \text{GPa},H_{\text{a}}=1591.5\frac{\text{A}}{\text{m}}\right)}{m_{\text{Meissner}}\left(T=16\ \text{K},P=53.8\ \text{GPa},H_{\text{a}}=1591.5\frac{\text{A}}{\text{m}}\right)}\right| = \frac{2.69 \times 10^{-9}\ \text{Am}^2}{2.858 \times 10^{-9}\ \text{Am}^2} = 0.94 \qquad (38)$$

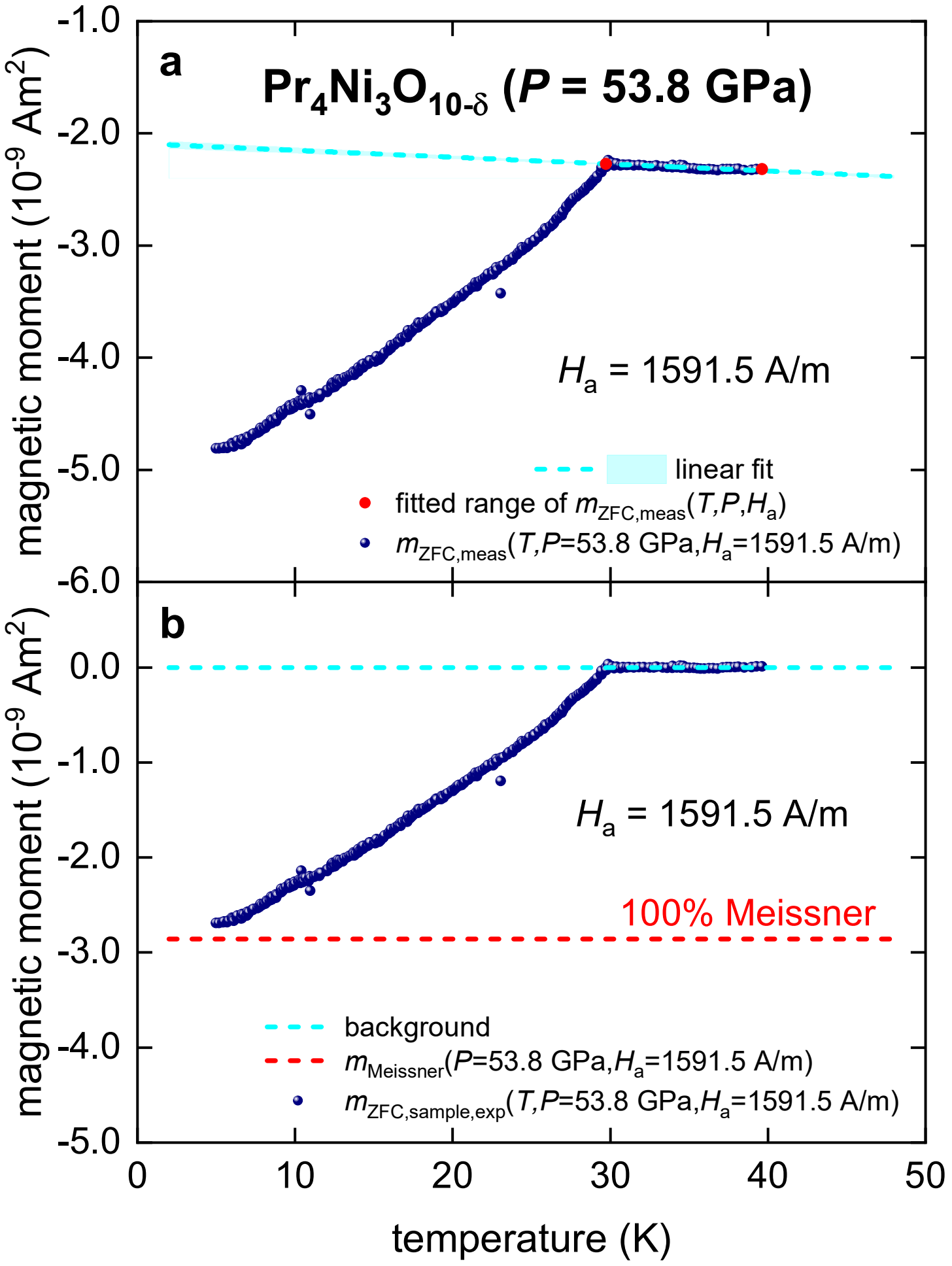

**Figure 4.** (a) $m_{\mathrm{ZFC,measured}}\left(T, P = 53.8\ \mathrm{GPa}, H_{\mathrm{a}} = 1591.5\ \frac{\mathrm{A}}{\mathrm{m}}\right)$ curves in $Pr_4Ni_3O_{10-\delta}$ single crystal [12]. Free fitting parameters for the background line (dash cyan line, Equation 17): $m_{\mathrm{ZFC,0,meas}}(P, H_{\mathrm{a}}) = -(2.09 \pm 0.02) \times 10^{-9}\ \mathrm{Am}^2$, and $k(P, H_{\mathrm{a}}) = -(6.1 \pm 0.5) \times 10^{-1}\ \ \mathrm{Am}^2/\mathrm{K}$. (b) $m_{\mathrm{ZFC,Meissner}}\left(P = 53.8\ \mathrm{GPa}, H_{\mathrm{a}} = 1591.5 \frac{\mathrm{A}}{\mathrm{m}}\right)$ and $m_{\mathrm{ZFC,sample,exp}}\left(T, P = 53.8\ \mathrm{GPa}, H_{\mathrm{a}} = 1591.5\ \frac{\mathrm{A}}{\mathrm{m}}\right)$. The ratio $f_{exp/Meissner} \equiv \left|\frac{m_{\mathrm{ZFC,sample,exp}}\left(T=5.2\ \mathrm{K}, P=53.8\ \mathrm{GPa}, H=1591.5\frac{\mathrm{A}}{\mathrm{m}}\right)}{m_{\mathrm{Meissner}}\left(P=53.8\ \mathrm{GPa}, H_{\mathrm{a}}=1591.5\frac{\mathrm{A}}{\mathrm{m}}\right)}\right| = 0.94$.

### 4.4. $H_{\mathrm{a}} = 2387.3\ \frac{\mathrm{A}}{\mathrm{m}}$

Calculated Meissner moment for the sample at $P = 42.2$ GPa and $H_{\mathrm{a}} = 2387.3 \frac{\mathrm{A}}{\mathrm{m}}$ is:

$$m_{\mathrm{ZFC,Meissner}}\left(T = 16\ K, P = 42.2\ \mathrm{GPa}, H_{\mathrm{a}} = 1591.5 \frac{\mathrm{A}}{\mathrm{m}}\right) = \left(4.356 \times 10^{-13}\ \mathrm{m}^3\right) \times \frac{2387.3 \frac{\mathrm{A}}{\mathrm{m}}}{1-0.7635} = 4.356 \times 10^{-9}\ \mathrm{Am}^2. \tag{39}$$

Experimental data for the sample at $P = 42.2\ \mathrm{GPa}$ and $H_\mathrm{a} = 2387.3\ \frac{\mathrm{A}}{\mathrm{m}}$ are reported in Figure S3,e [12]. We replot this dataset in Figure 5,a together with the background fit with Equation 17; the derived fitting parameters are provided in the caption of Figure 5. In Figure 5,b the dataset of $m_\mathrm{ZFC,sample,exp}\left(T, P = 42.2\ \mathrm{GPa}, H_\mathrm{a} = 2387.3\ \frac{\mathrm{A}}{\mathrm{m}}\right)$ is shown. The calculated ratio by Equation 18 is:

$$f_{exp/Meissner} \equiv \left|\frac{m_\mathrm{ZFC,sample,exp}\left(T=7.0\ \mathrm{K},P=42.2\ \mathrm{GPa},H_\mathrm{a}=2387.3\frac{\mathrm{A}}{\mathrm{m}}\right)}{m_\mathrm{Meissner}\left(T=16\ \mathrm{K},P=42.2\ \mathrm{GPa},H_\mathrm{a}=238\ \ .3\frac{\mathrm{A}}{\mathrm{m}}\right)}\right| = \frac{4.94\times 10^{-9}\ \mathrm{Am^2}}{4.398\times 10^{-9}\ \mathrm{Am^2}} = 1.10 \qquad (40)$$

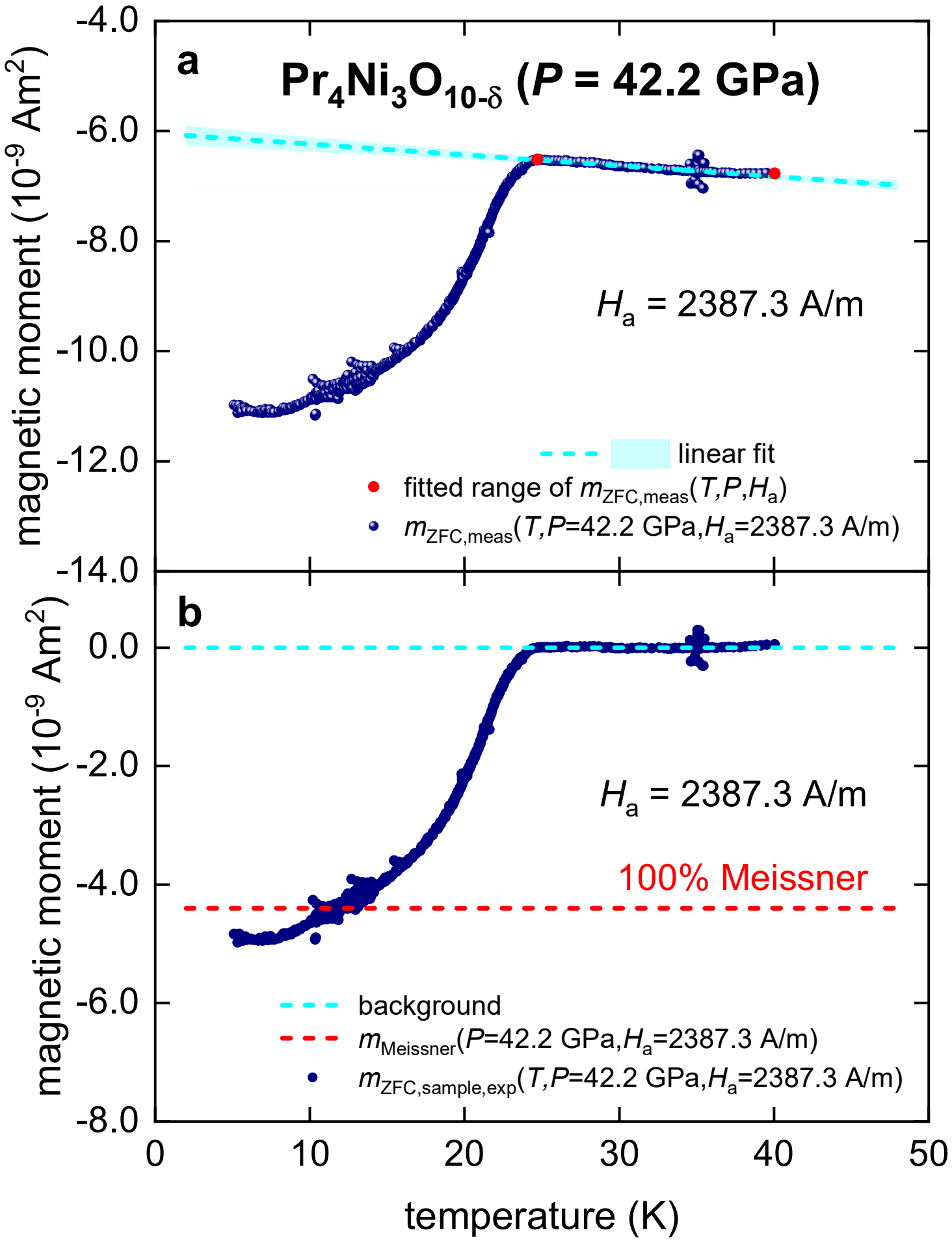

**Figure 5.** (a) $m_\mathrm{ZFC,measured}\left(T, P = 42.2\ \mathrm{GPa}, H_\mathrm{a} = 2387.3\ \frac{\mathrm{A}}{\mathrm{m}}\right)$ curves in $Pr_4Ni_3O_{10-\delta}$ single crystal [12]. Free fitting parameters for the background line (dash cyan line, Equation 17): $m_\mathrm{ZFC,0,meas}(P, H_\mathrm{a}) = -(6.0 \pm 0.1) \times 10^{-9}\ \mathrm{Am^2}$, and $k(P, H_\mathrm{a}) = -(2.0 \pm 0.3) \times 10^{-12}\ \mathrm{Am^2/K}$. (b) $m_\mathrm{ZFC,Meissner}\left(P = 42.2\ \mathrm{GPa}, H_\mathrm{a} = 2387.3\frac{\mathrm{A}}{\mathrm{m}}\right)$ and $m_\mathrm{ZFC,sample,exp}\left(T, P = 42.2\ \mathrm{GPa}, H_\mathrm{a} = 2387.3\ \frac{\mathrm{A}}{\mathrm{m}}\right)$. The ratio $f_{exp/Meissner} \equiv \left|\frac{m_\mathrm{ZFC,sample,exp}\left(T=7.0\ \mathrm{K},P=42.2\ \mathrm{GPa},H=2387.3\frac{\mathrm{A}}{\mathrm{m}}\right)}{m_\mathrm{Meissner}\left(P=42.2\ \mathrm{GPa},H_\mathrm{a}=2387.3\frac{\mathrm{A}}{\mathrm{m}}\right)}\right| = 1.10$.

Calculated Meissner moment for the sample at $P = 53.8 \text{ GPa}$ and $H_{\text{a}} = 2387.3 \ \frac{\text{A}}{\text{m}}$ is:

$$m_{\text{ZFC,Meissner}} \left( T = 16 \ K, P = 53.8 \text{ GPa}, H_{\text{a}} = 2387.3 \ \frac{\text{A}}{\text{m}} \right) = \left( 4.246 \times 10^{-13} \text{ m}^3 \right) \times \frac{2387.3 \frac{\text{A}}{\text{m}}}{1-0.7635} = 4.287 \times 10^{-9} \text{ Am}^2. \tag{41}$$

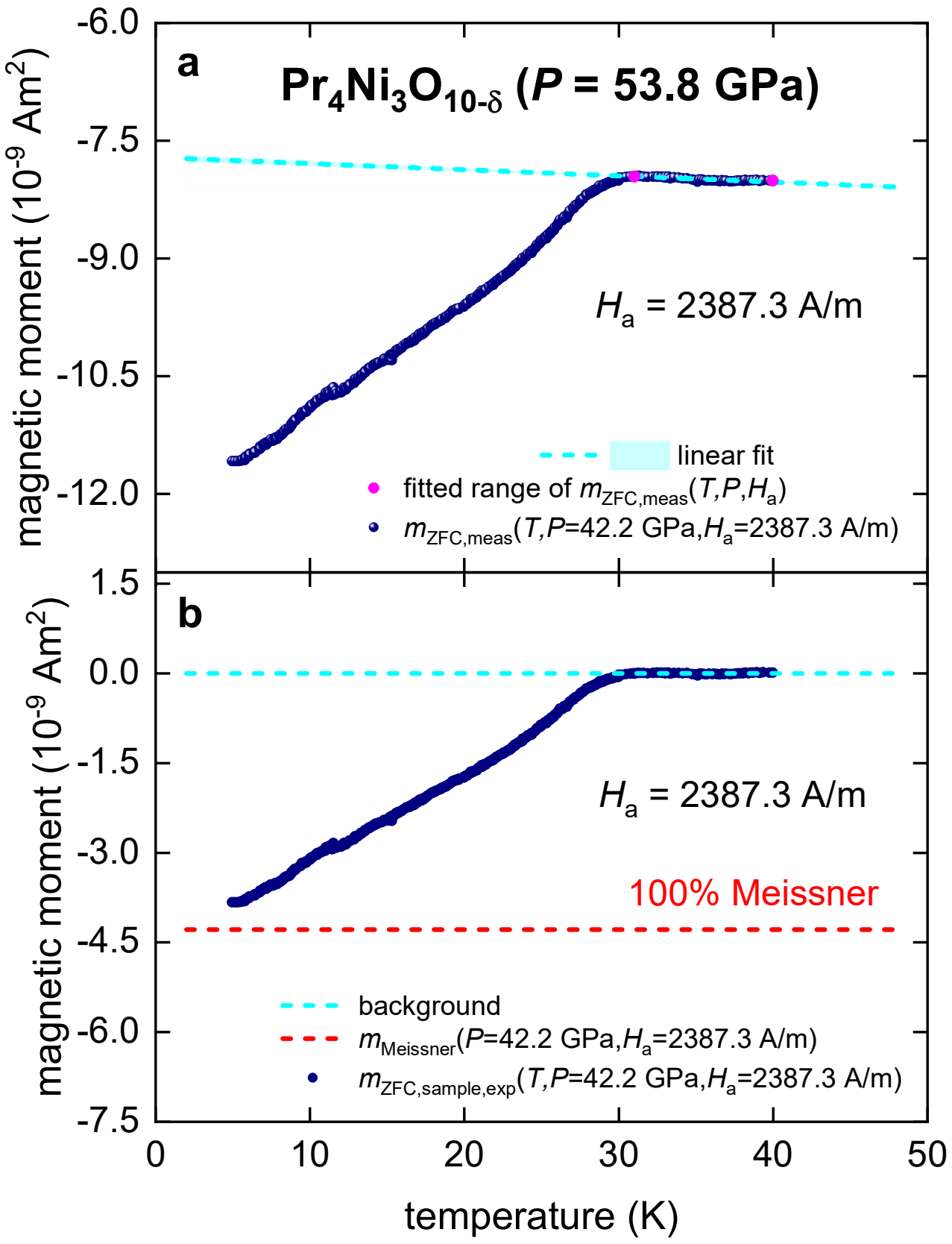

**Figure 6.** (a) $m_{\text{ZFC,measured}} \left( T, P = 53.8 \text{ GPa}, H_{\text{a}} = 2387.3 \ \frac{\text{A}}{\text{m}} \right)$ curves in $Pr_4Ni_3O_{10-\delta}$ single crystal [12]. Free fitting parameters for the background line (dash cyan line, Equation 17): $m_{\text{ZFC,0,meas}}(P, H_{\text{a}}) = -(7.71 \pm 0.02) \times 10^{-9} \text{ Am}^2$, and $k(P, H_{\text{a}}) = -(7.9 \pm 0.6) \times 10^{-12} \text{ Am}^2/\text{K}$. (b) $m_{\text{ZFC,Meissner}} \left( P = 53.8 \text{ GPa}, H_{\text{a}} = 2387.3 \frac{\text{A}}{\text{m}} \right)$ and $m_{\text{ZFC,sample,exp}} \left( T, P = 53.8 \text{ GPa}, H_{\text{a}} = 2387.3 \ \frac{\text{A}}{\text{m}} \right)$. The ratio $f_{exp/Meissner} \equiv \left| \frac{m_{\text{ZFC,sample,exp}} \left( T=5.2 \text{ K}, P=53.8 \text{ GPa}, H=2387.3 \frac{\text{A}}{\text{m}} \right)}{m_{\text{Meissner}} \left( P=53.8 \text{ GPa}, H_{\text{a}}=2387.3 \frac{\text{A}}{\text{m}} \right)} \right| = 0.893$.

Experimental data for the sample at $P = 53.8 \text{ GPa}$ and $H_{\text{a}} = 2387.3 \ \frac{\text{A}}{\text{m}}$ are reported in Figure S3,f [12]. We replot this dataset in Figure 6,a together with the background fit with Equation 15; the derived fitting parameters are provided in the caption of Figure 6. In Figure 6,b the dataset of $m_{\text{ZFC,sample,exp}}\left(T, P = 53.8\ \text{GPa}, H_{\text{a}} = 2387.3\ \frac{\text{A}}{\text{m}}\right)$ is shown. The calculated ratio by Equation 16 is:

$$f_{exp/Meissner} \equiv \left|\frac{m_{\text{ZFC,sample,exp}}\left(T=5.5\ \text{K},P=53.8\ \text{GPa},H_{\text{a}}=2387.3\ \frac{\text{A}}{\text{m}}\right)}{m_{\text{Meissner}}\left(T=16\ \text{K},P=53.8\ \text{GPa},H_{\text{a}}=2387.3\ \frac{\text{A}}{\text{m}}\right)}\right| = \frac{3.83\times10^{-9}\ \text{Am}^2}{4.287\times10^{-9}\ \text{Am}^2} = 0.893 \qquad (42)$$

## V. Discussion

First of all, we recognize the remarkable experimental achievement in detecting the diamagnetic state of highly compressed RP nickelates by several research groups [11–14].

It is also worth noting that magnetization measurements are generally more challenging to perform than electrical resistance measurements, especially in the case of high-pressure superconductors [42–45].

As we mentioned above, despite several research groups used the concept of internal susceptibility $|\chi_{\text{in}}|$ to estimate the superconducting volume fraction in the sample (Equation 3), here we are pointing out the basic concept which we rephrase from the statement made in Ref. [30]:

*One caveat is that the values of* $N$ *for* $\chi = -1$ *derived from exact analytical solutions apply only to superconductors in the complete shielding (Meissner) state. Once a type-II superconductor enters the mixed state, the magnetic susceptibility* $\chi$ *varies with the applied field and is no longer constant, violating one of the core assumptions underlying the treatment of* $N$ *as a constant geometric factor.*

Our approach is built upon this primary postulate. While we agree that $|\chi_{\text{in}}|$ can be calculated and used as a practical metric to characterize a superconductor in the mixed state (together with many other approaches in this topic in practical superconductivity [30,31,46–51]), we contend that it should not be interpreted as the superconducting volume fraction of the sample.

Because we found no literature source providing a rigorous derivation of Equation 3, we highlight the need for the community to carefully examine its validity. Should future theoretical and experimental studies confirm the correctness of Equation 3, we will gladly adopt it. At present, however, a striking empirical observation remains: across all published reports on Ruddlesden–Popper (RP) nickelate single crystals that apply Equation 3, the reported superconducting phase fraction is consistently around 80% [11–14]:

$$f = |\chi_{\text{in}}| \cong 0.80 \tag{42}$$

However, the consideration based on Equation 18 results in $f$ varying from 50% to 100% [15,16,19,52] (the latter value is the finding in this report).

In contrast, evaluating the data using Equation 18 yields superconducting volume fractions $f$ spanning from 50% to 100% [15,16,19,52] (with 100% obtained in the present study). This distribution is more physically plausible, as variations in synthesis conditions and sample quality across different research teams and sample batches naturally lead to differing phase fractions.

There are two probable reasons why the ratio $f_{exp/Meissner} \equiv \left|\frac{m_{\text{ZFC,sample,exp}}(T,P,H_{\text{a}})}{m_{\text{Meissner}}(T,P,H_{\text{a}})}\right|$ is slightly below 1 for one set of experimental conditions and slightly above unity for another:

1. *Geometric approximation of the sample*.

Throughout the considerations above (following the approach used in all published studies on ZFC measurements of pressurized Ruddlesden–Popper (RP) nickelates [11–14]) we assumed that the sample geometry can be approximated as a cylinder to calculate the magnetometric demagnetization factor, $N$. However, inspecting published micrographs of real RP nickelate single crystals reveals that a cylindrical geometry is only a first-order approximation. Consequently, the calculated value of N is not exact, introducing uncertainties into the derived $m_{\text{Meissner}}(T, P, H_{\text{a}})$ values.

2. *Extrapolation of the unit-cell volume.*

Our analysis evaluated magnetization measurements taken at $P = 42.2\ \text{GPa}$ and $P = 53.8\ \text{GPa}$, whereas low-temperature X-ray diffraction (XRD) data were only available at $P = 40.2\ \text{GPa}$, $P = 44.3\ \text{GPa}$, and $P = 49.1\ \text{GPa}$. Accordingly, the unit-cell volume $V_{\text{unit cell}}(P = 42.2, T = 16\ \text{K})$ was obtained by linear interpolation between the experimental values at $P = 40.2\ \text{GPa}$ and $P = 44.3\ \text{GPa}$. By contrast, $V_{\text{unit cell}}(P = 53.8\ \text{GPa}, T = 16\ \text{K})$ had to be determined via linear extrapolation from the values measured at $P = 44.3\ \text{GPa}$ and $P = 49.1\ \text{GPa}$. Because linear extrapolation is inherently less reliable than interpolation (particularly at high pressures where compressibility can be nonlinear) the resulting $m_{\text{Meissner}}(T, P = 53.8\ \text{GPa}, H_{\text{a}})$ value carries greater uncertainty.

## VI. Conclusions

In summary, we proposed a procedure for processing zero-field-cooled (ZFC) magnetization data and demonstrated its application to pressurized single-crystal $Pr_4Ni_3O_{10-\delta}$ at $P = 42.2\ \text{GPa}$ and $P = 53.8\ \text{GPa}$, using raw data reported by Pei et al. [12]. Based on our analysis, we conclude that a 100% Meissner state was observed in pressurized single-crystal $Pr_4Ni_3O_{10-\delta}$ by Pei et al. [12]. Finally, we emphasize the need for the community to establish — or validate our proposed — formal protocol for deriving the superconducting volume fraction from ZFC experiments.

## Data availability statement

The data that support the findings of this study are available from the corresponding author upon reasonable request.

## Declaration of interests

The author declares that they have no known competing financial interests or personal relationships that could have appeared to influence the work reported in this paper.

**Acknowledgement**

The work was carried out within the framework of the state assignment of the Ministry of Science and Higher Education of the Russian Federation for the IMP UB RAS. E.F.T gratefully acknowledges the research funding from the Ministry of Science and Higher Education of the Russian Federation under the Ural Federal University Program of Development within the Priority-2030 Program.